\documentclass[conference]{IEEEtran}

\usepackage{amsmath,amssymb}
\usepackage{newtxtext}
\IfFileExists{ntxsym.vf}{\IfFileExists{ntxmi5.vf}{\usepackage{newtxmath}}{}}{}
\usepackage{tikz}
\usepackage{booktabs}
\usepackage{graphicx}
\usepackage[hidelinks]{hyperref}
\usepackage{xurl}

\newcommand{\system}{SpaceNASim}
\newcommand{\nasim}{NASim}

\title{SpaceNASim: Contact-Aware Penetration-Testing Simulation for Satellite--Ground Systems}

\author{\IEEEauthorblockN{Tyler Cody}
\IEEEauthorblockA{\textit{School of Data Science} \\
\textit{University of Virginia}\\
Charlottesville, USA \\
tcody@virginia.edu}
\and
\IEEEauthorblockN{Peter A. Beling}
\IEEEauthorblockA{\textit{School of Data Science} \\
\textit{University of Virginia}\\
Charlottesville, USA \\
beling@virginia.edu}
}

\begin{document}
\maketitle

\begin{abstract}
Cyber attack paths in satellite--ground systems are constrained by orbital contact, yet network penetration-testing simulators commonly treat reachability as static.  We present \system, a Gymnasium-compatible wrapper around unmodified \nasim{} 0.12.0 that adds mission time, half-open contact windows, multi-tick actions, waiting, critical telemetry, tracking, and command (TT\&C) phases, and a mission-consequence rule.  We instantiate three synthetic benchmarks containing 1, 3, and 6 low-Earth-orbit spacecraft, generate 48-hour contact traces from archived public two-line elements, and evaluate static and temporal variants with 200 paired deterministic seeds per condition (3,600 episodes).  For a transparent cost-first scheduler, always-on reachability overestimated six-hour mission-impact probability by 39.5 percentage points (95\% paired-bootstrap CI: 32.5--46.5) at every size and underestimated restricted mean time-to-impact by 3.10--3.78 hours.  A contact-aware earliest-impact scheduler raised temporal impact probability by 39.0--39.5 points, reduced restricted mean time-to-impact by 3.10--3.73 hours, and eliminated a 93.4\% temporally blocked-action fraction relative to cost-first scheduling.  Temporal checking sustained 4,671 environment steps/s in the largest benchmark with 0.101 MiB peak traced Python allocation.  These paired comparisons examine the effect of integrating action-duration-aware scheduled contact with cyber prerequisites, mission phase, and mission consequence while holding the underlying cyber transition model fixed.  Omitting scheduled contact materially changes measured attack-feasibility and timing for the supplied schedulers.
\end{abstract}


\section{Introduction}
Satellite missions join enterprise services, mission operations, ground stations, radio links, and spacecraft into a single cyber-physical system.  NIST's ground-segment profile treats command and control as a chain of terrestrial and space-facing components \cite{nistir8401}.  Its hybrid-satellite-network profile emphasizes interfaces among independently operated elements with different assurance levels \cite{nistir8441}.  An assessment of this chain can establish that a ground station has the requisite network access to a spacecraft and still leave a consequential question unanswered.  Will the spacecraft be visible from that station for long enough to complete an action when the mission is sensitive to its effects?

Consider two attempts to perform the same operation from the same station with identical privileges.  One begins early in a pass.  The other begins just before loss of signal.  Both attempts encounter an active link at the instant they begin, yet only the first may have enough time to finish.  Even an operation that completes during a pass may fall outside the mission phase in which it would have a particular consequence.  A daily list of connected endpoints would obscure both distinctions.  An assessment conducted over a six-hour response horizon must preserve them.

\subsection{From network paths to mission outcomes}
An attack graph can describe sequences of actions that lead from an initial state to a violation of a security property \cite{sheyner2002automated}.  The two attempts above could follow the same path through a graph of network privileges.  To distinguish their outcomes, the model must also account for the time at which each action begins and how long it takes.

A Markov decision process (MDP) lets an assessor ask how a policy behaves under these constraints.  What can the decision maker observe, which action does it choose, and what happens when the action fails?  Reinforcement learning (RL) provides one way to obtain a policy through interaction with such a model \cite{yousefi2018rl,schwartz2019nasim}.  Even for a fixed policy, the estimate of mission impact depends on which constraints the model enforces.

The layered reference model for RL with attack graphs (LRM-RAG) treats the relationship between a network and the representation on which decisions are based as a problem of \emph{grounding} \cite{cody2022layered}.  A particular difficulty arises when connectivity changes during the interval over which a representation is used.  A model can accurately describe a network at the time of its construction and subsequently admit actions that the network can no longer support.  An initially absent connection can also become available during a test.  An assessor who wants to estimate the earliest possible mission impact has to account for both changes.

Orbital motion supplies a useful case in which part of that change can be anticipated.  Given orbital elements, station coordinates, and an elevation threshold, one can compute a sequence of prospective visibility intervals before an experiment begins.  Within the simulation, the clock then determines which interval applies.  This lets us vary the treatment of contact while holding the network configuration fixed.  It also lets us distinguish the schedule the environment enforces from the information a scheduler uses.  A simulator can enforce a future loss of contact even when the decision maker has no advance knowledge of it.

\subsection{Research question and contributions}
We use the Network Attack Simulator (\nasim) to conduct paired experiments \cite{schwartz2019nasim,nasimsoftware}.  Its Gymnasium interface exposes the actions and observations of a network model with configurable costs and stochastic outcomes.  Network access can change as an episode progresses, but the passage of mission time alone does not cause a link in the base scenario to disappear.  We add a mission layer around an unmodified, pinned release of \nasim{} so that the same underlying cyber process can be evaluated with and without scheduled contact.

\emph{How much can scheduled satellite--ground contact change the measured feasibility and timing of a cyber path when the underlying cyber transition model is held fixed?}  We use the SPARTA technique Replay: Command Packets (EX-0001.01) as a common label for the final simulated action \cite{sparta2026}.  The benchmark assigns safe-mode entry to a successful replay that satisfies both the contact and critical uplink conditions.  This synthetic rule supplies a measurable mission endpoint.  The model omits radio waveforms, anti-replay protocol details, live exploitation, and spacecraft dynamics after impact.

We use three transparent schedulers to examine how a change in the environment affects the interpretation of a fixed policy and how different policies perform within that environment.  The benchmark supplies candidate paths to the two path-based schedulers.  Holding these inputs fixed makes it possible to study the timing of a given path without introducing variation from graph generation or policy training.

We make four contributions.
\begin{enumerate}
  \item We formally integrate action-duration-aware contact, cyber prerequisites, mission phase, and mission consequence while preserving the underlying \nasim{} transition function.
  \item We implement \system, a validated Gymnasium wrapper with separate mission YAML, archived orbital inputs, derived traces, augmented observations, and reproducible experiment tooling.
  \item We provide three satellite--ground benchmarks and evaluate three transparent baselines over 3,600 seeded episodes using paired uncertainty estimates.
  \item We empirically characterize the error induced by always-on reachability and the computational cost of correcting it.
\end{enumerate}
\noindent The artifact contains the inputs and derived outputs.  Reproduction uses archived orbital data, rebuilds figures and tables from raw run records, and rejects incomplete experiment matrices.

Section~II relates attack graphs, decision processes, and space-security testbeds to the problem of scheduled connectivity.  Sections~III and IV specify the mission model and its implementation.  Section~V presents the paired experiments.  Sections~VI and VII interpret the results and delimit their validity.  Section~VIII covers ethics, and Section~IX concludes.

\section{Background and Related Work}
An unsuccessful episode can have several explanations.  A path may lack a prerequisite, a stochastic transition may fail, the remaining contact may be too short, or a completed action may have no consequence in the current mission phase.  Each explanation calls for different information in a model.  We organize the literature around where that information enters an assessment and which conclusions it supports.

\subsection{Attack graph generation and analysis}
The semantics of a path depend first on what the vertices and edges of the graph denote.  Dacier and Deswarte's privilege graph expresses relationships among privileges \cite{dacier1994privilege}.  Phillips and Swiler relate network configuration and the capabilities attributed to an attacker to alternative sequences of actions \cite{phillips1998graph}.  In a state-enumeration approach, a vertex can describe a state of the modeled system, and an edge describes a transition between states.  Sheyner \emph{et al.} use model checking to generate scenario graphs that collect executions violating a specified property \cite{sheyner2002automated}.  The property matters.  Reaching a spacecraft endpoint and causing a specified change in a spacecraft's mission state are different terminal conditions, even when they involve the same endpoint.

Dependency graphs expose relationships among conditions and actions.  Under the assumption that acquired privileges persist, Ammann \emph{et al.} represent the dependencies needed for analysis without enumerating every order in which independent privileges can be obtained \cite{ammann2002scalable}.  The logical attack graphs of Ou \emph{et al.} record how facts follow from other facts through inference rules in MulVAL \cite{ou2006scalable}.  The multiple-prerequisite graphs of Ingols \emph{et al.} make the conjunction of conditions required for an action explicit in NetSPA \cite{ingols2006practical}.  These representations make it possible to examine shared dependencies among many candidate paths.  They also make it important to state which conditions, once established, remain true.

For example, a ground host may retain a privilege through successive passes while its line of sight to a spacecraft alternates between presence and absence.  Persistence of privilege is consistent with intermittence of contact.  Treating the two conditions identically would lose a distinction of interest to a satellite operator.  A model can retain both by indexing connectivity by time or by evaluating a separate contact predicate when an action is attempted.

Kaynar separates reachability analysis, selection of the attack graph model, construction of the graph, and its subsequent use \cite{kaynar2016taxonomy}.  This separation gives the analyst a choice about when to incorporate time.  One can generate a structure that records opportunities at different times, or supply a network description to a simulator that evaluates opportunities as its state evolves.  We take the latter approach.  The enumerated benchmark paths give the path-based schedulers a common set of candidates.  They carry no assertion that all paths satisfying a security property have been generated.

\subsection{Reinforcement learning for penetration testing}
A decision process assigns behavioral meaning to a representation of the network.  Its state determines which distinctions can affect subsequent transitions.  Its observation model determines which of those distinctions are available to the decision maker.  Transition probabilities and rewards specify how the environment responds to actions and how outcomes are valued.  A policy can be evaluated once those choices have been made, irrespective of the method used to obtain it.

One line of research starts from a generated graph.  Yousefi \emph{et al.} simplify an attack graph into a transition graph and use Common Vulnerability Scoring System (CVSS) information in a reward matrix for Q-learning \cite{yousefi2018rl}.  Hu \emph{et al.} use paths in a MulVAL-derived attack tree to construct a matrix representation for deep RL, incorporating exploitability information into the rewards \cite{hu2020automated}.  The graph construction step determines which dependencies the learner encounters.  Vulnerability scores provide information about the modeled weaknesses.  A contact schedule must come from a separate source.

A second line of research supplies a network model with which an agent interacts directly.  In the formulation of Schwartz and Kurniawati, actions in a simulator generate observations and rewards as the episode unfolds \cite{schwartz2019nasim}.  In this setting an observed trajectory is one realization under a particular policy, initial condition, and sequence of stochastic outcomes.  A collection of trajectories can inform subsequent graph analysis, but the absence of a trajectory from a sample does not establish its infeasibility.  This distinction is important for interpreting the impact probabilities reported here.  They describe how often a scheduler attained the objective within a horizon.

These choices affect the design of a controlled comparison.  When time is part of a generated graph, a different schedule may require changing that graph.  When a simulator reads the schedule separately, it can evaluate the same candidate path under two contact assumptions while keeping its cyber description unchanged.  We use this property to compare the same network under scheduled and continuous contact.  Table~\ref{tab:literature} compares the questions that several representations support.

\begin{table*}[t]
  \caption{Representations used in path and mission analysis. Each row identifies a question addressed by the cited work and the information needed to interpret an answer.}
  \label{tab:literature}
  \centering
  \footnotesize
  \setlength{\tabcolsep}{4pt}
  \renewcommand{\arraystretch}{1.18}
  \begin{tabular}{@{}p{0.255\textwidth}p{0.328\textwidth}p{0.365\textwidth}@{}}
    \toprule
    \textbf{Representation} & \textbf{Question} & \textbf{Information used in the analysis} \\
    \midrule
    Scenario graph \cite{sheyner2002automated} & Which executions violate a property? & Initial states, transitions, and a security property. \\
    Dependency graph \cite{ammann2002scalable,ou2006scalable,ingols2006practical} & Which prerequisites do paths share? & Conditions, dependencies, and persistence assumptions. \\
    Graph-based RL \cite{yousefi2018rl,hu2020automated} & Which paths does a learned policy favor? & Graph-derived transitions and a reward specification. \\
    Network simulation \cite{schwartz2019nasim,nasimsoftware} & What can a policy observe and achieve? & Scenario, observation model, and stochastic outcomes. \\
    Terrain and task models \cite{gangupantulu2022terrain,rishu2023enhancing} & Which features change the value of a route? & Obstacles, communication attributes, and objectives. \\
    Temporal attack graphs \cite{mathov2019iot,ngo2024temporal} & When can changing connectivity affect risk? & Time-indexed conditions and an assessment objective. \\
    Contact planning \cite{burleigh2008contact,moy2023contact} & When can a communication path be used? & Opportunities for communication ordered in time. \\
    \midrule
    \system{} (this study) & How does contact affect six-hour impact? & Cyber state, duration, contact, phase, and impact rule. \\
    \bottomrule
  \end{tabular}
\end{table*}

\subsection{Cyber terrain and task-specific decision processes}
Cyber terrain describes features of a network that give a location or a route significance for a particular activity.  Gangupantulu \emph{et al.} illustrate the distinction between two ways to represent an obstacle by introducing firewalls into rewards and into state dynamics \cite{gangupantulu2022terrain}.  A cost changes the relative value of an action to a decision maker.  A change to the transition law can affect what happens even when the decision maker disregards cost.  A third possibility is to determine that an action cannot complete under the prevailing physical conditions.  In that case the simulator must also specify what happens to time, cost, and state when the action is attempted.

Consider a host that lies on several routes to a critical asset.  Its prominence in crown jewel analysis follows from its position on those routes \cite{gangupantulu2021crown}.  If the task begins with possession of the data, the relevant routes lead away from the asset \cite{cody2022exfiltration}.  In a surveillance detection study, the value of visiting the same host depends on what can be learned there and the exposure incurred \cite{huang2022surveillance}.  These distinctions matter to a defender deciding where a sensor would add visibility \cite{rahman2024operations}.  They can also arise within a single assessment as the objectives of a campaign change \cite{cody2022continuous}.

The task also determines which properties of a communication link the model must retain.  Rishu \emph{et al.} distinguish protocol and payload in exfiltration path analysis \cite{rishu2023enhancing}.  Wang \emph{et al.} model the stages of establishing command and control \cite{wang2023channels} and subsequently examine how the available communication alternatives change when the model includes both public and Tor networks \cite{wang2024tor}.  In the satellite case, the question is whether a particular operation fits within a pass.  We retain the operation's duration and the link's visibility intervals while abstracting from protocol and payload.

Cyber-physical studies extend the objective beyond traversal of a computer network.  Liu and Konstantinou use a power-network MDP to assess damaging action sequences \cite{liu2019power}.  Bhattacharya \emph{et al.} combine discrete cyber actions and continuous physical effects in hybrid attack graphs for smart buildings \cite{bhattacharya2020emulation}.  Other formulations include iterative network hardening \cite{banik2023defense} and reward-augmented attack graphs for smart grids and industrial control systems \cite{ibrahim2023security,ibrahim2024industrial}.  In \system{}, physical conditions enter at two points.  Orbital geometry constrains whether an operation can take place.  A stipulated mission rule determines whether completion changes the outcome being measured.  Only the first of these has a basis in propagated orbital data.

\subsection{Representation, grounding, and dynamic networks}
LRM-RAG organizes penetration-testing systems into four groups of processes concerning the real network and its interface, attack graph generation, MDP construction, and machine learning \cite{cody2022layered}.  Of particular interest here is the distinction between information obtained from a network and information supplied by the analyst.  A topology can describe how components are connected.  A task designer must still specify what counts as success.  A model intended to inform an assessment should make the origin of each of these inputs clear.

Within MDP construction, the reference model distinguishes a generic process from refinements for terrain, adversary, and task.  These distinctions provide a way to read the design of \system{}.  The base \nasim{} process supplies cyber state, action costs, and stochastic outcomes.  Contact plays the role of time-varying terrain shared by all schedulers in a trace.  Assumptions about available actions and advance information delimit the capabilities attributed to a decision maker.  The critical phase, safe-mode rule, and horizon specify the task.  We vary the scheduler while holding the available cyber actions fixed.  The comparison therefore concerns decision rules and information, with no separate models of adversary skill.

The correspondence is partial.  The benchmark begins with a synthetic network specification and a contact trace derived offline.  It has no interface to an operational network, generates no exhaustive attack graph, and trains no agent.  The reference model helps locate the decision-process assumptions being tested and identify which links to a physical system would require separate validation.

Dynamic networks raise a further question about when information must be refreshed.  In an assessment based on successive snapshots, a change that occurs between observations can leave the decision process temporarily out of date.  Mathov \emph{et al.} describe how mobility and physical proximity can change the conditions represented in an enterprise attack graph as IoT devices move \cite{mathov2019iot}.  A scheduled satellite pass illustrates a different case.  The model can represent a future change at construction time and apply it later as the simulation clock advances.  The accuracy of that description then depends on the prediction and the assumptions used to derive it.

Time has several meanings in security analysis.  Kumar \emph{et al.} use priced timed automata to study timing and resource constraints in attack trees \cite{kumar2015timed}.  Ngo \emph{et al.} study decoy placement in temporal Active Directory graphs, measuring the time from the first decoy trigger to arrival at the designated target \cite{ngo2024temporal}.  In the present study the clock starts at the sampled episode start, and we measure time to a specified mission effect.  We model no detection event.  The resulting interval includes time during which the relevant ground--space link is unavailable, whether or not a defender could observe any activity.

\subsection{Autonomous penetration-testing environments}
A \nasim{} scenario describes hosts, subnets, services, operating systems, processes, firewall rules, actions, and sensitive-host values \cite{schwartz2019nasim,nasimsoftware}.  Its interface lets a policy act on partial observations while the simulator retains the underlying network state.  This separation is useful in a satellite setting.  An observation that a link is currently available and a forecast of its remaining duration convey different information to a policy.  In either case the simulator needs a rule for deciding whether the entire operation fits.

Extensions of \nasim{} illustrate several ways to change the environment while retaining a common point of reference.  NASimEmu provides a shared interface for simulation and emulation, supporting studies of transfer between the two \cite{janisch2023nasimemu}.  E-NASim uses pre- and post-state descriptions grounded in MITRE ATT\&CK to refine the interpretation of action sequences \cite{koo2026enasim}.  NASimJax supports large-scale learning in JAX and examines how the topology of training networks affects generalization \cite{simon2026nasimjax}.  We retain the original network engine and evaluate a condition on the interval occupied by each space-facing action before invoking that engine.  This placement gives the two experimental contact modes a common implementation of cyber success and failure.

Gymnasium standardizes how an agent resets and steps an environment \cite{towers2024gymnasium}.  Two compatible environments can still give different meanings to a step.  A failed action might leave every state variable unchanged in one and consume the remainder of a pass in the other.  A test harness determines how to elicit and evaluate such differences \cite{cody2022test}.  The Behaviour Suite for Reinforcement Learning, for instance, isolates agent capabilities through separate experiments \cite{osband2020behaviour}.  In \system{}, the wrapper determines the outcome of a step.  The harness pairs runs by start time and seed, records why actions were blocked, and compares outcomes across contact assumptions.

\subsection{Space cybersecurity and scheduled connectivity}
Time-varying graph models distinguish the presence of an edge from the time required to traverse it \cite{casteigts2012time}.  Temporal reachability depends on the ordering of available edges and on how much time elapses before arrival \cite{whitbeck2012temporal}.  In satellite communications, delay-tolerant networking provides a setting in which communication opportunities need not occur simultaneously along a route \cite{fall2003dtn}.  Contact graph routing uses a plan of bounded communication opportunities to reason about delivery in space networks \cite{burleigh2008contact}.  Moy \emph{et al.} examine how the same opportunities can be represented as contacts in a graph or as repeated edges between nodes in a multigraph \cite{moy2023contact}.

These studies motivate keeping an explicit schedule separate from the enduring identity of a link.  The quantity that must fit inside a contact in \system{} is a configured action duration.  It does not estimate signal propagation time or derive transfer time from link capacity.  A communication opportunity alone cannot establish the cyber prerequisites of the action or the mission consequence of its completion.

Space-security frameworks supply another part of the description.  NIST's ground-segment and hybrid-network profiles identify interfaces across which assurance matters \cite{nistir8401,nistir8441}.  SPARTA supplies a vocabulary for labeling adversary behavior \cite{sparta2026}.  Neither the technique identifier nor the presence of an interface determines a probability of successful replay.  We specify the network, transition probabilities, and consequence rule separately so that the scenario assumptions remain visible.

Young and Leveson ground safety and security analysis in system-level losses \cite{young2014integrated}.  Entering safe mode might protect a spacecraft while interrupting a scheduled observation.  The benchmark records entry into safe mode.  Estimating lost service would also require the observation schedule and the time needed to restore service.

Existing testbeds support complementary kinds of evidence.  Merge/Space combines orbital data with synchronized virtual resources and models connectivity and bandwidth for multi-agent experiments \cite{collins2024mergespace}.  AegisSat combines a physical CubeSat, environmental emulation, and telemetry and attack datasets for detection research \cite{idan2025aegissat}.  Remy \emph{et al.} organize testbed fidelity around seven attributes and demonstrate a four-segment system with a radio-frequency link \cite{remy2025fidelity}.  These platforms offer ways of examining implementation and physical behavior that a discrete-event model leaves unresolved.  Our experiment uses repeated, paired episodes to isolate the effect of enforcing contact in a decision process that also requires cyber access, full action duration, and a phase-specific mission consequence.

\section{Temporal Mission Model}

\subsection{Base process and extension}
Let the base \nasim{} environment be a partially observed process
$\mathcal{N}=(S,A,P,R,\Omega,O)$, where $S$ is the cyber state, $A$ the discrete scan/exploit/escalation action set, $P$ the stochastic transition kernel, $R$ the base reward, and $O:S\rightarrow\Omega$ the selected full or partial observation.  \system{} adds
\begin{equation}
\mathcal{M}=(\mathcal{N},\mathcal{T},C,D,\Phi,I,H),
\end{equation}
where $\mathcal{T}=\{0,1,\ldots\}$ is discrete mission time, $C$ is a link contact schedule, $D:A\rightarrow\mathbb{N}^{+}$ gives action duration, $\Phi$ gives mission phase, $I$ is a set of mission-impact rules, and $H$ is the episode horizon.  One tick is 60 seconds and $H=360$ ticks in the benchmarks.

For link $\ell$, $C_\ell$ is a set of half-open intervals $[b,e)$.  An action beginning at tick $t$ with duration $d$ fits a contact only if
\begin{equation}
\operatorname{cover}(\ell,t,d) \iff \exists[b,e)\in C_\ell: b\leq t\ \land\ t+d\leq e. \label{eq:cover}
\end{equation}
Thus a one-tick action may start at $e-1$ but not at $e$, and a multi-tick action cannot straddle a contact boundary.  For a remote action targeting a mapped spacecraft endpoint, temporal feasibility additionally requires at least one mapped ground endpoint to have the \nasim{} access level and firewall/subnet reachability required by the action.  Non-space-facing actions retain base feasibility.

The extended state is $(s_t,t,m_t)$, where $m_t\in\{0,1\}$ records whether safe mode has been triggered.  Every action consumes its configured duration regardless of success, cyber failure, or temporal blocking.  A final discrete \textsc{Wait} action consumes one tick and has a small cost.  When a remote action is blocked solely by Eq.~\eqref{eq:cover}, the cyber state is unchanged, the observation reports a connection error, and the base action cost is charged.  Otherwise, \system{} delegates exactly once to \nasim's $P$ and $R$.

An impact rule is a tuple $(a,x,\phi,r_I)$ for action identity $a$, target endpoint $x$, phase $\phi$, and mission reward $r_I$.  Impact occurs when (i) the delegated \nasim{} action succeeds, (ii) its full interval fits an active link, (iii) $\Phi(t,d)=\phi$, and (iv) no prior impact occurred.  The transition sets $m_{t+d}=1$, adds $r_I$, and terminates the episode.  This exact-once guard prevents repeated rewards.  A successful replay outside the critical phase changes the ordinary cyber state but does not enter safe mode.

\subsection{Interface}
The public constructor is \texttt{SpaceNASimEnv(scenario, contact\_mode, fully\_obs)}.  \texttt{contact\_mode="trace"} applies $C$. \texttt{"always"} makes all declared dynamic links continuously available while leaving phase windows and all other semantics unchanged.  The action space is the original flat \nasim{} space followed by \textsc{Wait}.  The observation concatenates the flattened \nasim{} observation with normalized elapsed time, one current-contact bit per dynamic link, a critical-phase bit, and a safe-mode bit.  Step metadata gives the pre-action tick, duration, active contacts, feasibility, blocking reason, phase, safe mode, and impact.  The wrapper passes Gymnasium's environment checker \cite{towers2024gymnasium}.

\begin{figure*}[t]
  \centering
  \includegraphics[width=0.94\textwidth]{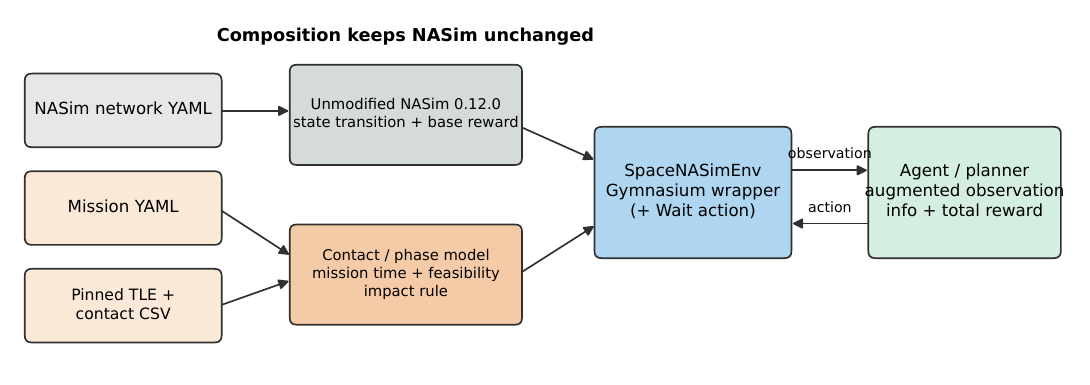}
  \caption{\system{} composes temporal and mission semantics around unmodified \nasim.  Only temporally feasible cyber actions are delegated to the base transition.  The wrapper adds time, contact/phase observations, \textsc{Wait}, and exact-once mission impact.}
  \label{fig:architecture}
\end{figure*}

Figure~\ref{fig:architecture} shows the extension boundary.  The standard network YAML is parsed by \nasim.  A separate mission YAML references it and adds endpoints, links, action durations, paths, phases, and rules.  The contact CSV remains a separate derived data product, avoiding hundreds of embedded intervals in the network definition.

\subsection{Semantic design choices}
Several seemingly small choices determine whether the temporal model remains auditable.  First, link and phase intervals are half-open.  Closed intervals would assign the same boundary tick to consecutive windows, while open intervals would discard it from both.  Equation~\eqref{eq:cover} gives every tick one interpretation and supports direct tests at $b-1$, $b$, $e-1$, and $e$.  Requiring full-duration coverage is conservative: an action that would outlast the pass is blocked before \nasim{} mutates the cyber state.  A start-only test would incorrectly accept long actions near loss of signal.

Second, time advances after every attempted action.  Allowing a failed exploit or blocked replay to consume no time would let a policy retry indefinitely at a single mission instant, decoupling the transition count from the pass schedule.  The same rule applies to stochastic cyber failure and temporal failure, although only the latter sets \texttt{blocked\_reason}.  The base action cost is preserved on a blocked attempt because the decision was made and the modeled work was initiated. \textsc{Wait} has its own smaller cost.  Researchers can change these configured costs, but they cannot silently obtain free retries.

Third, the phase predicate must cover the entire action just as the link does.  This prevents a command begun in the final critical tick from receiving impact if it completes after the critical procedure has ended.  Link availability and mission phase are deliberately separate: a pass can be active during a nominal phase, and a critical phase could be declared when only a different station has visibility.  Impact requires their conjunction plus base cyber success.

Fourth, schedule knowledge is an agent assumption.  The simulator does not treat the schedule as hidden state.  Contact bits expose current availability in the observation.  The complete CSV is available to the contact-aware reference scheduler because the present study evaluates temporal planning.  The study does not address orbit or schedule inference.  A future partially informed policy can omit future windows, add prediction error, or receive a rolling schedule without changing the transition semantics.  This separation also prevents the \texttt{always} counterfactual from erasing mission phase: only contact coverage changes between modes.

Finally, termination represents the paper's measured mission objective.  Real safe mode may permit continued activity.  Making the impact exact-once and terminal gives an unambiguous time-to-impact.  Nonterminal effects, recovery actions, and cascades can be expressed by extending $m_t$ to a richer mission state.  Those extensions answer different questions.

\subsection{Step contract and diagnostic state}
Table~\ref{tab:stepcontract} summarizes the transition contract.  Separating a temporal block from a cyber failure is important for policy evaluation.  In both cases the attempt consumes time and incurs its action cost.  A cyber failure was evaluated by \nasim's stochastic kernel and can produce its ordinary failure observation, whereas a temporal block was rejected before that kernel ran.  Treating both as a generic ``failure'' would make it impossible to measure whether a scheduler learned the cyber path or merely issued it at the wrong time.  Conversely, adding contact flags without gating the transition would let an agent observe orbital state while the spacecraft remained reachable, which would leave the temporal gate unevaluated.

\begin{table}[t]
  \caption{\system{} step contract.  $s$ is \nasim{} cyber state. $d=D(a)$. $c_a$ is base action cost.}
  \label{tab:stepcontract}
  \centering
  \scriptsize
  \begin{tabular}{llll}
    \toprule
    Case & Cyber transition & Time & Distinguishing output \\
    \midrule
    \textsc{Wait} & $s'=s$ & $t'=t+1$ & \texttt{wait=true} \\
    Base success & $s'\sim P(s,a)$ & $t'=t+d$ & \texttt{success=true} \\
    Base failure & $s'\sim P(s,a)$ & $t'=t+d$ & base failure fields \\
    Contact block & $s'=s$ & $t'=t+d$ & \texttt{no\_active\_contact} \\
    Mission impact & $s'\sim P(s,a)$ & $t'=t+d$ & safe mode, terminal \\
    \bottomrule
  \end{tabular}
\end{table}

The returned \texttt{info} dictionary makes this distinction available without requiring an agent to parse observations.  \texttt{time\_tick} is the pre-action tick, while \texttt{duration\_ticks} records the increment, so a log reconstructs every action interval.  \texttt{active\_contacts} lists links active at that pre-action tick. \texttt{temporal\_feasible} states the full-interval decision. \texttt{blocked\_reason} is null or the temporal cause, and phase, safe mode, and mission impact expose the mission layer.  These fields are diagnostics.  They become policy inputs only if a caller uses them.  Standard agents receive only the declared observation.

The implementation resolves a space-facing action to all dynamic links whose target endpoint maps to that \nasim{} host.  It accepts the action if any such link covers the interval and its source host is compromised with sufficient access and permitted base traffic.  This existential rule supports multiple stations without inventing a second cyber transition.  If two stations are simultaneously ready, \nasim{} still evaluates the action once.  The mission YAML retains the chosen path's station identifier for schedulers, while the environment independently enforces readiness, preventing a path annotation from granting access.

\section{Implementation and Benchmark}

\subsection{Offline contact generation}
The artifact pins six public weather-satellite TLE records retrieved from CelesTrak on 12 August 2026 \cite{celestrak2026weather}.  We propagate a 48-hour interval beginning 2026-08-12 00:00 UTC with Skyfield 1.55, which uses the corrected SGP4 formulation described by Vallado \emph{et al.} \cite{skyfield2026,vallado2006sgp4}.  Ground locations are illustrative public coordinates near Wallops (37.9402$^\circ$ N, 75.4664$^\circ$ W), Svalbard (78.2298$^\circ$ N, 15.4078$^\circ$ E), and Honolulu (21.3069$^\circ$ N, 157.8583$^\circ$ W).  The labels make no claim about an operator's infrastructure.

\begin{figure*}[t]
  \centering
  \includegraphics[width=0.93\textwidth]{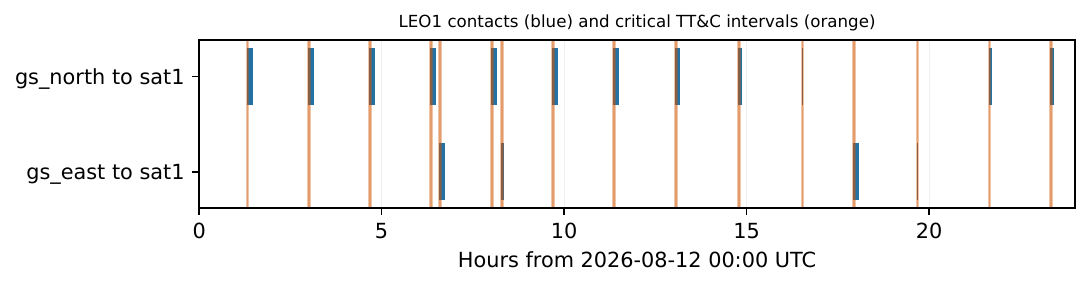}
  \caption{First 24 hours of the LEO1 trace.  Blue intervals are ground--space contact at a 10-degree mask.  Orange intervals are critical uplink phases.  An action must fit wholly inside both applicable intervals to cause impact.}
  \label{fig:timeline}
\end{figure*}

For each minute boundary, Skyfield computes topocentric elevation.  A tick is active only if both its beginning and end are at least 10 degrees above the horizon, a conservative discretization that guarantees boundary coverage.  Consecutive active ticks are compressed into half-open windows.  The first up-to-three ticks of each usable pass form a critical uplink interval.  Figure~\ref{fig:timeline} illustrates the single-spacecraft trace.  Generator validation checks hash-pinned input and output, interval ordering, fixed expected windows, and agreement with Skyfield rise/set events.  Manifests record UTC epoch, threshold, duration, tick size, window counts, generation time, and SHA-256 digests.  Reproduction uses the archived TLE and Skyfield's built-in timescale.  No live service is required.

\subsection{Cyber scenarios}
The benchmarks scale from one spacecraft and two stations (LEO1), to three spacecraft and two stations (LEO3), to six spacecraft and three stations (LEO6).  Their respective counts are 4/6/10 modeled hosts, 2/6/18 dynamic links, 32/97/236 contact intervals, 32/97/236 critical intervals, and 2/6/18 enumerated attack paths.  The flat base action spaces contain 32, 48, and 80 actions before \textsc{Wait}.

Each path begins with an HTTP exploit against enterprise/mission operations, escalates through an operations process, discovers connected subnets, compromises a ground host over SSH, escalates there, discovers the spacecraft subnet, and attempts a TT\&C replay.  The exploit probabilities are 0.90 for enterprise and replay and 0.85 for the ground hop.  Privilege escalation succeeds with probability 1.0.  These values create stochastic retries and carry no estimate of field vulnerability prevalence.  Every ground--space pair has a path, and every spacecraft has the same replay-to-safe-mode rule.  Terrestrial and space hosts, services, and weaknesses are synthetic.  The experiment tests scheduling under contact.  The experiment does not assess exploit realism.

\subsection{Correctness and reproducibility}
The Python 3.10--3.12 package pins \texttt{nasim==0.12.0} and leaves that dependency unmodified.  Sixteen tests cover schema errors, half-open boundaries, multi-tick coverage, wait behavior, temporal blocking without cyber-state mutation, exact-once safe mode, replay outside phase, seeding, Gymnasium compliance, fixed contacts and hashes, comparison with Skyfield events, and a scripted end-to-end attack.  An equivalence regression applies identical non-mission actions and random seeds to base \nasim{} and \texttt{contact\_mode="always"}.  The cyber observation slice, transition, termination flags, and base reward agree.  This regression is limited to configurations with mission rewards disabled or not triggered, as required by the extension's design.

Each experiment condition can be run independently by scenario and seed.  A completed episode is written to a temporary JSON file and atomically renamed.  \texttt{--resume} skips existing records, so interruption does not discard prior work.  Consolidation rejects duplicate keys.  Analysis refuses to run unless a manifest and every scenario/mode/policy/seed record are present.  Raw JSON records include the paired start tick, impact, capped impact time, blocking and action counts, total reward/cost, elapsed time, and throughput.  The manifest captures Python, platform, and key package versions.

\section{Evaluation}

\subsection{Questions, policies, and measures}
We ask:
\begin{itemize}
  \item \textbf{RQ1:} How much does always-on reachability misestimate six-hour impact probability and time-to-impact?
  \item \textbf{RQ2:} Does schedule awareness reduce temporal blocking and restricted mean time-to-impact?
  \item \textbf{RQ3:} What runtime and Python-allocation overhead accompanies temporal modeling as the benchmark grows?
\end{itemize}

We evaluate three intentionally transparent baselines.  \emph{Random} samples uniformly from actions whose target has been discovered.  It neither filters contacts nor uses the pass schedule.  \emph{Cost-first} chooses the enumerated path with minimum summed base action cost, retries failed steps, and repeatedly attempts replay after satisfying prerequisites.  It does not consult contact or phase.  \emph{Contact-aware} chooses the path whose known contact/critical schedule permits the earliest impact, breaking ties by path cost.  It completes terrestrial prerequisites and waits before replay until the selected link and phase are active.  These transparent reference schedulers make the effect of contact assumptions directly observable without learned-policy instability.  Cost-first is contact-blind, contact-aware uses the known schedule, and random provides a policy-dependent reference.  The evaluation characterizes environment semantics for these schedulers.

For each benchmark, contact mode, and policy, we use seeds 0--199.  A seed deterministically sets \nasim{} outcomes, policy randomness, and a start offset drawn uniformly from the first 1,440 trace ticks.  The same seed and start are paired across static and trace modes.  This yields $3\times2\times3\times200=3{,}600$ episodes.  An episode ends at safe-mode impact or six hours.

We report impact probability, restricted mean time-to-impact (RMTI), temporally blocked actions divided by all actions (including wait), and accumulated base action cost.  For RMTI, we assign non-impact episodes the six-hour horizon.  For comparisons, we first compute per-seed paired differences and then use 10,000 bootstrap resamples of those pairs for percentile 95\% confidence intervals \cite{efron1994bootstrap}.  We retain all conditions and unsuccessful episodes.  Distribution summaries use medians and interquartile ranges (IQRs).  The reported comparisons apply to the fixed policies and synthetic scenarios evaluated here.

\subsection{RQ1: static reachability error}
\begin{figure*}[t]
  \centering
  \includegraphics[width=0.91\textwidth]{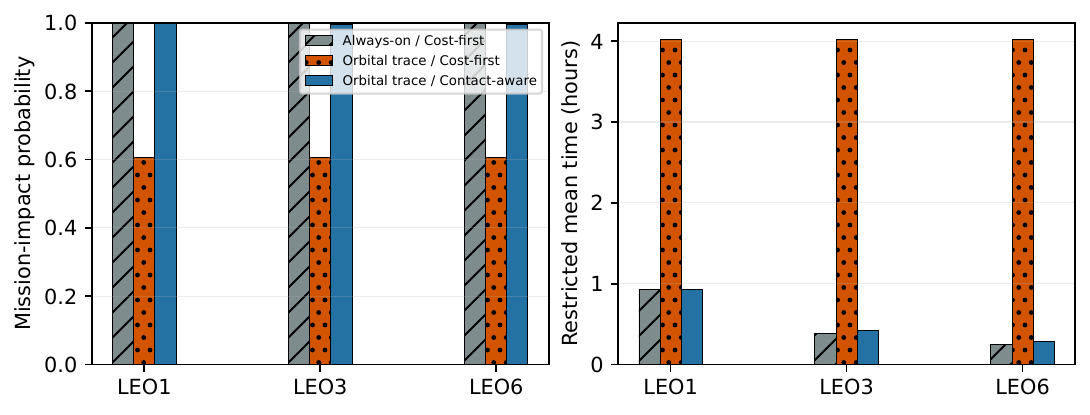}
  \caption{Mission-impact probability and restricted mean time-to-impact.  Bars show measured condition means.  Paired bootstrap intervals are reported in the text and raw CSV.}
  \label{fig:outcomes}
\end{figure*}

Table~\ref{tab:outcomes} and Fig.~\ref{fig:outcomes} present the principal outcomes.  Cost-first achieved impact in every always-on episode but only 60.5\% of trace episodes at each size.  The paired trace-minus-static difference is $-0.395$ (95\% CI $[-0.465,-0.325]$), so static reachability overestimated six-hour impact by 39.5 percentage points.  The equality across sizes is expected: equal path costs deterministically select the same first path, allowing this baseline to isolate the link-model counterfactual.

Always-on cost-first RMTI was 0.93, 0.39, and 0.25 hours for LEO1, LEO3, and LEO6, while trace RMTI was 4.02 hours in all three.  Paired trace-minus-static increases were 3.10 hours (CI 2.80--3.39), 3.64 hours (3.34--3.93), and 3.78 hours (3.48--4.07).  Static modeling changed both measured impact probability and the estimated time available to a defender.

The random policy shows that the magnitude is policy- and scale-dependent.  Trace-minus-static impact differences were $-0.015$ (CI $[-0.040,0.005]$) for LEO1, $-0.445$ ($[-0.515,-0.380]$) for LEO3, and $-0.365$ ($[-0.430,-0.300]$) for LEO6.  As more spacecraft actions enter the flat space, random selection has more possible replays, but most attempts fail the dynamic link constraint.  The 39.5-point difference applies to cost-first scheduling in these scenarios.

\begin{table}[t]
  \caption{Measured outcomes over 200 seeds per row.  RMTI caps non-impact at six hours. Blocked is the mean temporally blocked fraction.}
  \label{tab:outcomes}
  \centering
  \resizebox{\columnwidth}{!}{\begin{tabular}{lllrll}
\toprule
Scenario & Links & Policy & Impact & RMTI (h) & Blocked \\
\midrule
LEO1 & Always-on & Cost-first & 1.000 & 0.93 & 0.000 \\
LEO1 & Orbital trace & Cost-first & 0.605 & 4.02 & 0.934 \\
LEO1 & Orbital trace & Contact-aware & 1.000 & 0.93 & 0.000 \\
LEO3 & Always-on & Cost-first & 1.000 & 0.39 & 0.000 \\
LEO3 & Orbital trace & Cost-first & 0.605 & 4.02 & 0.934 \\
LEO3 & Orbital trace & Contact-aware & 0.995 & 0.42 & 0.000 \\
LEO6 & Always-on & Cost-first & 1.000 & 0.25 & 0.000 \\
LEO6 & Orbital trace & Cost-first & 0.605 & 4.02 & 0.934 \\
LEO6 & Orbital trace & Contact-aware & 0.995 & 0.29 & 0.000 \\
\bottomrule
\end{tabular}
}
\end{table}

\subsection{RQ2: value of schedule awareness}
Within trace mode, contact-aware impact probability was 1.000, 0.995, and 0.995, compared with 0.605 for cost-first.  Paired aware-minus-cost-first gains were 0.395 (CI 0.325--0.465), 0.390 (0.320--0.460), and 0.390 (0.320--0.460).  Contact awareness reduced RMTI by 3.10 hours (CI 2.80--3.39), 3.60 hours (3.29--3.91), and 3.73 hours (3.43--4.03).  Contact-aware medians (IQRs) were 0.88 h (0.53--1.32), 0.33 h (0.20--0.55), and 0.20 h (0.13--0.30), respectively.  The one non-impact contact-aware episode in each of LEO3 and LEO6 had no selected feasible impact opportunity remaining inside its sampled six-hour horizon.

Cost-first repeatedly issued the final replay when the scheduled link was absent, giving a mean temporally blocked fraction of 0.934 in all trace scenarios.  Contact-aware issued \textsc{Wait} instead, and its blocked fraction was zero.  The paired reduction was 0.934 (CI 0.920--0.947).  The distinction is semantic: waiting advances mission time without falsely invoking the base cyber transition.

Accumulated base action cost further shows the consequence of modeling blocked attempts.  In trace mode cost-first averaged 476.67 cost units at every size, whereas contact-aware averaged 8.39, 8.38, and 8.38.  The large gap comes from repeated charged replays. The absolute cost units are synthetic, but the comparison captures the cost of repeated blocked attempts.  Contact-aware trace and always-on outcomes were identical for LEO1.  For LEO3 and LEO6, trace impact was 0.5 points lower (CIs include zero), and RMTI was 1.96 and 2.61 ticks higher.  The contact-aware scheduler attained nearly the same impact probability under scheduled and always-on contact.  The comparison with cost-first combines the effects of schedule information, path selection, and waiting.

\subsection{RQ3: computational overhead}
We separately measure environment mechanics to avoid conflating policy logic with simulation cost.  For each scenario and implementation, seven trials execute 2,000 repeated discovered-host service scans after a fixed reset.  We report median and IQR throughput.  Python's \texttt{tracemalloc} records peak traced allocation above the pre-construction baseline.  The host was an Apple arm64 system running macOS 15.6 and Python 3.12.13.  These microbenchmarks measure traced Python allocation and do not measure whole-process resident memory.

\begin{figure}[t]
  \centering
  \includegraphics[width=\columnwidth]{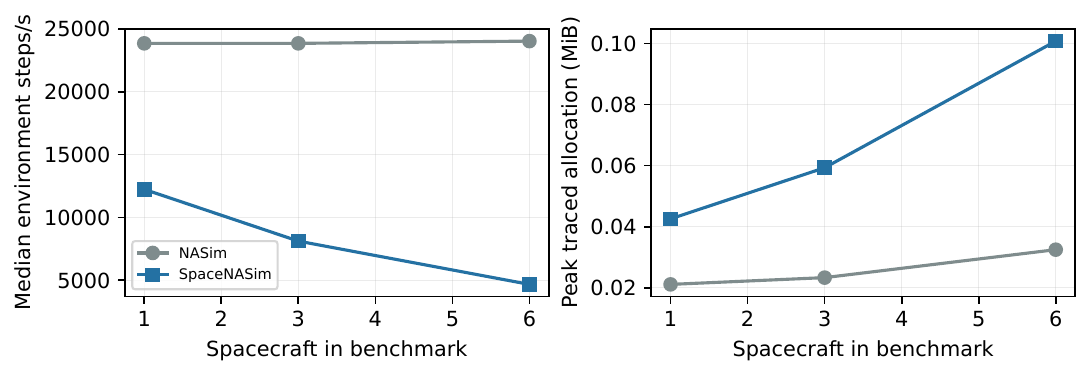}
  \caption{Seven-trial environment microbenchmark.  Points are medians.  The raw CSV includes throughput IQRs.  Allocation is Python memory traced during each trial.  Process RSS is not measured.}
  \label{fig:scaling}
\end{figure}

Base \nasim{} sustained 23,862, 23,862, and 24,041 steps/s across LEO1/3/6.  \system{} sustained 12,240 (IQR 12,205--12,267), 8,117 (8,081--8,130), and 4,671 (4,632--4,694) steps/s, corresponding to 1.95$\times$, 2.94$\times$, and 5.15$\times$ lower throughput.  Peak traced allocation was 0.043, 0.059, and 0.101 MiB for \system{}, versus 0.021, 0.023, and 0.033 MiB for base \nasim.  Figure~\ref{fig:scaling} shows increasing contact-processing cost as benchmark size grows.  The extension incurs substantial relative but small absolute computational overhead: throughput is 5.15$\times$ lower than base \nasim{} at LEO6, yet the largest tested case still evaluates 4,671 sequential actions per second without an accelerator.

\section{Discussion}

\subsection{What the counterfactual measures}
The always-on condition removes the scheduled link requirement while retaining the cyber transition model, cyber prerequisites, mission phases, consequence rule, policy, seed, and episode start.  The per-seed difference measures how much the reported outcome changes when this benchmark ignores contact.  In particular, the always-on condition still requires the designated critical phase.  Even with continuous connectivity, the first cyber success need not produce immediate mission impact.

The cost-first comparison is especially useful because equal path costs cause the scheduler to select the same first path at all sizes.  Its 39.5-point static overestimate reflects repeated attempts outside scheduled coverage and the six-hour cap.  The repetition of that estimate across sizes follows from the selection rule.  The random scheduler samples a different distribution as the benchmark grows, with more opportunities and more actions unrelated to the objective.  Its non-monotonic LEO3 and LEO6 differences illustrate the dependence of a measured contact effect on how the policy samples the action space.

Restricted mean time-to-impact (RMTI) complements impact probability.  Calculating a mean only over successful episodes would remove the starts for which an opportunity was missed altogether.  Capping unsuccessful episodes at six hours retains those pairs and makes the response horizon explicit.  For example, every one of the 79 unsuccessful cost-first trace episodes in LEO1 contributes six hours to the mean.  Changing the horizon could alter both the number of successes and the contribution of those censored observations.  The reported mean therefore answers a question about this six-hour interval.

\subsection{Implications for representation and grounding}
\begin{figure*}[t]
  \centering
  \begin{tikzpicture}[x=1cm,y=1cm,font=\footnotesize,
      labeltext/.style={anchor=west,inner sep=0pt},
      comparison/.style={line width=0.75pt,->,>=stealth},
      panel/.style={line width=0.45pt,rounded corners=2pt}]
    \definecolor{env}{RGB}{24,77,108}
    \definecolor{choice}{RGB}{137,62,16}
    \definecolor{ink}{RGB}{33,41,47}
    \node[align=center,text=ink,inner sep=0pt] at (8.55,4.34)
      {\textbf{Fixed across comparisons}\quad LEO1 cyber model, mission phases, impact rule, six-hour horizon, and 200 paired starts};
    \draw[ink!55] (0,4.05)--(17.1,4.05);
    \draw[comparison,env] (4.95,3.10)--(4.95,3.66)--(10.05,3.66)--(10.05,3.10);
    \node[fill=white,inner sep=2pt,text=env] at (7.50,3.66) {\textbf{RQ1}\enspace Change contact enforcement};
    \foreach \x/\mode/\scheduler/\counttext/\timevalue in
      {4.95/Always-on/Cost-first/200/0.93,10.05/Scheduled/Cost-first/121/4.02,15.15/Scheduled/Contact-aware/200/0.93}{
      \draw[panel,draw=ink!40,fill=ink!2] (\x-1.95,0.69) rectangle (\x+1.95,3.00);
      \node[text=env] at (\x,2.63) {\textbf{\mode}};
      \node[text=choice] at (\x,2.08) {\textbf{\scheduler}};
      \draw[ink!30] (\x-1.73,1.78)--(\x+1.73,1.78);
      \node[text=ink] at (\x,1.47) {\counttext\ of 200};
      \node[text=ink] at (\x,0.98) {\timevalue\ h};
    }
    \node[labeltext,text=env] at (0,2.63) {\textbf{Terrain}};
    \node[labeltext,text=choice] at (0,2.08) {\textbf{Scheduler}};
    \node[labeltext,text=ink] at (0,1.47) {Mission impacts};
    \node[labeltext,text=ink] at (0,0.98) {Restricted mean};
    \draw[comparison,choice] (10.05,0.59)--(10.05,0.07)--(15.15,0.07)--(15.15,0.59);
    \node[fill=white,inner sep=2pt,text=choice] at (12.60,0.07) {\textbf{RQ2}\enspace Change scheduler};
  \end{tikzpicture}
  \caption{The mission task is fixed across all three LEO1 conditions.  In the terminology of LRM-RAG \cite{cody2022layered}, RQ1 varies the modeled terrain by enforcing contact.  RQ2 compares schedulers on the same terrain.  Counts follow from the impact probabilities over 200 episodes per condition in Table~\ref{tab:outcomes}.}
  \label{fig:grounding}
\end{figure*}
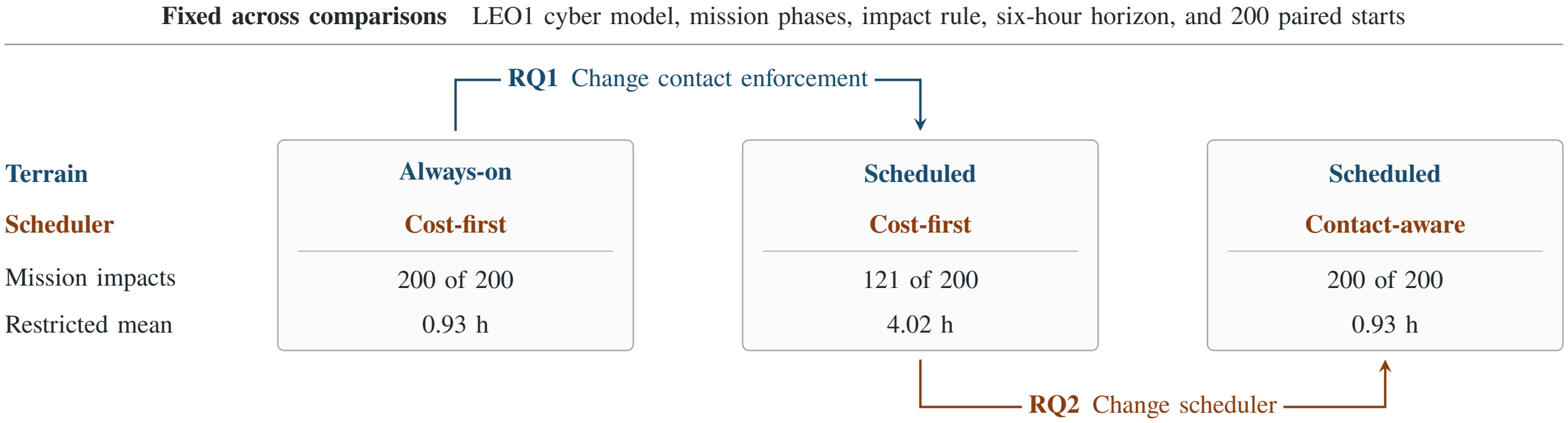

Figure~\ref{fig:grounding} places two comparisons from Section~V side by side.  In LEO1, always-on cost-first and scheduled contact-aware execution both produce 200 impacts in 200 episodes and an RMTI of 0.93~h at the reported precision.  Viewed in isolation, this agreement might suggest that modeling contact makes little difference.  Holding the cost-first scheduler fixed when enforcing contact reveals the effect.  Only 121 episodes reach the objective and RMTI rises to 4.02~h.

The first comparison changes whether the environment enforces scheduled contact.  The second keeps that property fixed and changes the scheduler, including its access to future windows, path selection criterion, and use of waiting.  The second comparison measures the combined effect of those choices.  It cannot assign the improvement to advance information alone.  In particular, agreement of the outer conditions in Fig.~\ref{fig:grounding} establishes neither equivalence of the trajectories nor accuracy of the always-on model.  For an assessor comparing two studies, the schedule enforced by each environment and the schedule available to each decision maker are both material to the comparison.

The distinction also clarifies what the orbital data contribute to grounding.  The archived elements and propagation procedure let another investigator reconstruct when the specified geometry permits contact.  They provide no observations of an operator's actual use of those intervals.  By construction, the critical phase starts when a pass begins and lasts for three ticks or until the pass ends, whichever comes first.  A critical phase can be active while only a station other than the one selected by the scheduler has visibility.  Always-on mode retains the phase and removes the link-specific check.  The measured contact effect is therefore conditional on the chosen phase convention.  Applying the result to another mission would require evidence about when its ground resources are assigned and which operations matter during which intervals.

Predictability changes how a representation can be kept current.  With a fixed trace, simulation time can advance through many changes in connectivity without regenerating the cyber topology.  This is a limited instance of the dynamic grounding problem raised in LRM-RAG \cite{cody2022layered}.  An unanticipated station outage would pose a further problem.  The simulator's account of availability and the decision maker's forecast could then differ from one another and from the realized service.  Our experiments assume the supplied trace is authoritative and do not measure the effect of such discrepancies.

\subsection{Implications for attack graphs and cyber terrain}
Suppose an analyst retains only the sequence of cyber states from an episode.  An explicit wait and an attempt blocked by loss of contact can then appear as the same self-loop.  Waiting advances the clock by one tick at the configured wait cost.  A blocked attempt consumes the attempted action's duration and cost.  A path summary that discards both self-loops and elapsed time cannot recover when the next decision occurred.  This matters whenever the remaining duration of contact affects feasibility.

A second ambiguity arises after a successful cyber transition.  The operation may have completed during contact but outside the critical phase.  A summary that labels every such success as mission impact would merge two outcomes the benchmark deliberately separates.  For a graph derived from these simulations, retaining the action interval, the reason for any block, and the mission state alongside the cyber state would allow a reader to distinguish those cases.  Evaluating the coverage of such a graph remains an open question.

The distinction between a cost and a physical constraint also has an observable consequence.  In the scheduled experiments, cost-first pays repeatedly for actions that never reach the base transition kernel.  Raising the penalty could influence a policy that responds to cost.  A penalty alone would still leave open whether an attempted action changes the cyber state after contact has ended.  Explicitly enforcing interval coverage settles that question for every scheduler, including one that ignores the penalty.  Conversely, zero temporal blocks do not guarantee success.  In each of LEO3 and LEO6, the contact-aware scheduler had one non-impact episode despite recording no temporal blocks.

Equation~\eqref{eq:cover} supplies a boundary case for model-based testing \cite{utting2012taxonomy}.  For an eligible action with one available link, contact ending exactly at completion permits the cyber transition.  Ending one tick earlier blocks it.  Both trials can end without impact, but the step records distinguish them.  Such cases could guide tests of duration and interruption behavior in emulation or on hardware \cite{janisch2023nasimemu,collins2024mergespace,idan2025aegissat}.

\subsection{Typed tokens for cyber terrain and mission outcomes}
Terrain can influence rewards and transitions (Section~II-C).  For an RL agent that uses a large language model (LLM), terrain can also be represented in the agent's observation history.  Reflexion retains verbal feedback across trials \cite{shinn2023reflexion}.  Huang \emph{et al.} use typed failure tokens to connect failure predictions to recovery decisions \cite{huang2026failure}.

In the preceding example, \texttt{CONTACT\_BLOCK} could denote insufficient remaining contact.  If the action fits but the cyber transition fails, the token could be \texttt{CYBER\_FAILURE}.  A successful operation outside the critical phase could yield \texttt{OFF\_PHASE\_SUCCESS}.  All three leave the mission objective unmet.  A policy could use these tokens to distinguish a terrain constraint, a stochastic failure, and a mission timing condition when selecting its next action.  The tokens are proposed encodings of existing diagnostics.  None was used in the experiments.

An evaluator must distinguish a token inferred by the agent from one supplied by the environment.  Providing the simulator's blocking reason gives the agent part of the diagnosis.  Following the distinction between monitoring and planning in LLM agents \cite{huang2025capabilities}, an evaluator could first score the agent's own predictions against the step record, then provide the recorded type to assess decisions following a correct diagnosis.

\subsection{Reciprocal adaptation in shared domains}
Whole campaign emulation motivates repeated testing as a system changes \cite{cody2023campaign}.  An assessor could evaluate a scheduler on unseen contact traces, much as Procgen tests generalization to new environments \cite{cobbe2020procgen}.  A second question arises when another agent can change how a pass is used.  Wolk \emph{et al.} found that network defense policies in the CAGE challenge performed worse against an unfamiliar opponent \cite{wolk2022beyond}.  A future multi-agent study could vary the other policy while replaying the same orbital trace.

Orbital motion changes connectivity independently of the agents.  Moving target defense introduces deliberate changes to the environment \cite{sengupta2020moving}.  Bera \emph{et al.} used \nasim{} to measure how long an agent took to relearn after network changes \cite{bera2023deterring}.  In a shared domain the influence can be reciprocal \cite{xie2021influence}.  Suppose a defender reserves part of a pass for an integrity check.  A second agent may defer requests, creating a backlog that prompts the defender to revise future reservations.  Each agent thus changes the data from which the other learns, and the effects persist across passes \cite{narang2023multiplayer,brown2022stateful}.  To test whether adaptation became necessary, an assessor could ask in each direction whether one agent's change caused the other's existing policy to miss a mission requirement and whether an update restored performance.

\subsection{Assurance when agents can change}
A scheduler can choose a different action because the environment changed or because the scheduler revised its own decision rule.  Model-based testability of metacognitive systems extends the assessment to the mechanism that monitors performance and authorizes a revision \cite{cody2026model}.  The layers of LRM-RAG \cite{cody2022layered} help specify the test.  The contact model defines the terrain, the agent model identifies what the scheduler may revise and when, and the mission model supplies the criterion for judging the result.

For example, a scheduler might monitor discrepancies between expected and realized service time and revise its estimates when the discrepancy exceeds a specified tolerance.  Drift monitoring and transfer distance offer ways to detect departures from an operating envelope \cite{gama2014drift,adams2023transfer}.  A test could retain the observations that triggered the revision, check that only the authorized estimate changed, and compare decisions before and after the update on identical observation histories.  The contact trace and mission rule would remain fixed.

Operational resilience also depends on whether the system sustains or recovers the service the mission requires as its agents change \cite{cody2023towards,ross2021resilience}.  A scheduler could revise its estimate exactly as authorized yet restore service too late for a delivery deadline.  A test of resilience would follow the update through the next delivery and check its timing against that deadline.  The present experiments evaluate fixed schedulers and end at impact or at the horizon.

\section{Limitations and Validity}

The paired design isolates the modeled contact requirement for fixed schedulers.  Several limits apply to the interpretation of that comparison.
\begin{itemize}
    \item \textbf{Scope of the representation.}  We use LRM-RAG to distinguish inputs to the decision process.  The experiments address one aspect of grounding under a known schedule.  The benchmark paths are supplied, and the network and mission rules are synthetic.  The results establish neither completeness of an attack graph nor the validity of the reference model as a whole.

    \item \textbf{Model fidelity.}  \system{} is a discrete-event cyber decision model.  A TLE/SGP4 line-of-sight calculation establishes scheduled availability.  Link budget, weather, antenna slew, Doppler, coding, contention, latency, and RF interference are absent.  A single bit represents contact, and safe mode is a terminal label with no spacecraft-dynamics or flight-software execution.  The benchmarks are unsuitable for assessing a real mission or validating an exploit.  Hardware and RF platforms such as AegisSat and the four-segment testbed study different fidelity dimensions \cite{idan2025aegissat,remy2025fidelity}.

    \item \textbf{Scenario validity.}  Coordinates, services, topology, action costs, probabilities, and three-minute critical intervals are illustrative.  Public TLEs make timing reproducible.  Operational representativeness degrades after their epoch.  All spacecraft share one synthetic rule, and the command-replay abstraction assumes prerequisites that a correctly authenticated, replay-resistant TT\&C design should reject.  SPARTA mapping supplies a shared threat label without assigning likelihood or severity.  Generalization requires additional or operator-informed scenarios.

    \item \textbf{Policy validity.}  We evaluate three auditable heuristics.  Learned agents remain future work.  The contact-aware policy has perfect schedule knowledge and does not infer, predict, or adapt to schedule error.  Cost-first intentionally ignores time, and ties select a fixed path.  The random baseline's behavior changes with the enumerated action space.  These choices support direct comparison while limiting generality.  The headline cost-first result estimates the effect of the modeled contact gate for that fixed scheduler and benchmark construction.  The Gymnasium interface enables future evaluation with autonomous penetration-testing and reinforcement-learning policies.

    \item \textbf{Statistical and systems validity.}  Pairing controls start offsets and random seeds, but 200 seeds sample a single 48-hour TLE snapshot.  Bootstrap intervals describe repeated seeds in this benchmark.  Those intervals do not capture uncertainty over orbit catalogs, sites, mission designs, or adversaries.  RMTI's six-hour cap matches the stated response horizon and yields a horizon-restricted mean.  Runtime results are single-host microbenchmarks. Python allocation excludes native-library and interpreter memory.  Raw per-run records and trial summaries permit reanalysis.
\end{itemize}

\section{Ethics}
Penetration-testing research should be authorized and bounded.  The artifact contains no credentials, real exploit payloads, RF transmission capability, or operator network configuration.  Hostnames and vulnerabilities are synthetic.  Ground coordinates are illustrative.  All orbital data were public.  The modeled replay is an abstract \nasim{} action.  These design choices support defensive planning while reducing direct operational misuse.

\section{Conclusion}
A network path that satisfies the cyber prerequisites for a satellite operation can still lack an opportunity to complete it within the assessment horizon.  \system{} makes that opportunity explicit by checking action duration against scheduled contact and evaluating the mission consequence against a separate phase rule.  The wrapper preserves the base \nasim{} cyber transition process.  On the largest benchmark, the wrapper sustained 4,671 steps/s in the microbenchmark compared with 24,041 steps/s for the base simulator.

Across the three synthetic benchmarks, always-on reachability overstated the cost-first scheduler's six-hour impact probability by 39.5 percentage points and understated restricted mean time-to-impact by more than three hours.  With scheduled contact enforced, the scheduler using the full contact plan avoided temporal blocks and attained impact in 99.5--100\% of episodes.  The cost-first comparison measures the effect of the contact assumption.  The scheduled comparison measures how two decision rules perform under that constraint.

For assessments of changing networks, a useful distinction is between the conditions a model enforces, the future conditions a decision maker can anticipate, and the conditions under which an action has a consequence.  Orbital motion lets an investigator specify the first of these through a reproducible sequence of visibility intervals.  The other two require explicit assumptions about information and mission objectives.  Reporting all three makes it possible to interpret agreement between estimates obtained under different assumptions, as illustrated by LEO1.

A next step is to vary forecast accuracy and availability against a common realized schedule.  For agents that can revise their own decision rules, separating terrain, observations, and mission objectives would let an assessor trace an update from the evidence that prompted it to its effect on mission service.

\IEEEtriggeratref{65}
\bibliographystyle{IEEEtran}
\bibliography{refs}

\begin{thebibliography}{10}
\providecommand{\url}[1]{#1}
\csname url@samestyle\endcsname
\providecommand{\newblock}{\relax}
\providecommand{\bibinfo}[2]{#2}
\providecommand{\BIBentrySTDinterwordspacing}{\spaceskip=0pt\relax}
\providecommand{\BIBentryALTinterwordstretchfactor}{4}
\providecommand{\BIBentryALTinterwordspacing}{\spaceskip=\fontdimen2\font plus
\BIBentryALTinterwordstretchfactor\fontdimen3\font minus
  \fontdimen4\font\relax}
\providecommand{\BIBforeignlanguage}[2]{{%
\expandafter\ifx\csname l@#1\endcsname\relax
\typeout{** WARNING: IEEEtran.bst: No hyphenation pattern has been}%
\typeout{** loaded for the language `#1'. Using the pattern for}%
\typeout{** the default language instead.}%
\else
\language=\csname l@#1\endcsname
\fi
#2}}
\providecommand{\BIBdecl}{\relax}
\BIBdecl

\bibitem{nistir8401}
S.~Lightman, T.~Suloway, and J.~Brule, ``Satellite ground segment: Applying the
  cybersecurity framework to satellite command and control,'' National
  Institute of Standards and Technology, {NIST} IR 8401, 2022.

\bibitem{nistir8441}
J.~McCarthy, D.~Mamula, J.~Brule, K.~Meldorf, R.~Jennings, J.~Wiltberger,
  C.~Thorpe, J.~Dombrowski, O.~Lattin, and S.~Sepassi, ``Cybersecurity
  framework profile for hybrid satellite networks ({HSN}),'' National Institute
  of Standards and Technology, {NIST} IR 8441, 2023.

\bibitem{sheyner2002automated}
O.~Sheyner, J.~Haines, S.~Jha, R.~Lippmann, and J.~M. Wing, ``Automated
  generation and analysis of attack graphs,'' in \emph{Proceedings of the 2002
  {IEEE} Symposium on Security and Privacy}, 2002, pp. 273--284.

\bibitem{yousefi2018rl}
M.~Yousefi, N.~Mtetwa, Y.~Zhang, and H.~Tianfield, ``A reinforcement learning
  approach for attack graph analysis,'' in \emph{17th {IEEE} International
  Conference on Trust, Security and Privacy in Computing and
  Communications/12th {IEEE} International Conference on Big Data Science and
  Engineering ({TrustCom/BigDataSE})}, 2018, pp. 212--217.

\bibitem{schwartz2019nasim}
J.~Schwartz and H.~Kurniawati, ``Autonomous penetration testing using
  reinforcement learning,'' \emph{arXiv preprint arXiv:1905.05965}, 2019.

\bibitem{cody2022layered}
T.~Cody, ``A layered reference model for penetration testing with reinforcement
  learning and attack graphs,'' in \emph{2022 IEEE 29th Annual Software
  Technology Conference (STC)}, 2022, pp. 41--50.

\bibitem{nasimsoftware}
\BIBentryALTinterwordspacing
J.~Schwartz, ``{NASim}: Network attack simulator, version 0.12.0,'' Software
  repository, 2023, accessed: 2026-08-12. [Online]. Available:
  \url{https://github.com/Jjschwartz/NetworkAttackSimulator}
\BIBentrySTDinterwordspacing

\bibitem{sparta2026}
\BIBentryALTinterwordspacing
{The Aerospace Corporation}, ``{SPARTA}: {Replay: Command Packets}
  ({EX-0001.01}),'' 2026, accessed: 2026-08-12. [Online]. Available:
  \url{https://sparta.aerospace.org/technique/EX-0001/01/}
\BIBentrySTDinterwordspacing

\bibitem{dacier1994privilege}
M.~Dacier and Y.~Deswarte, ``Privilege graph: An extension to the typed access
  matrix model,'' in \emph{Computer Security---{ESORICS} 94}, ser. Lecture
  Notes in Computer Science, vol. 875.\hskip 1em plus 0.5em minus 0.4em\relax
  Springer, 1994, pp. 319--334.

\bibitem{phillips1998graph}
C.~Phillips and L.~P. Swiler, ``A graph-based system for network-vulnerability
  analysis,'' in \emph{Proceedings of the 1998 Workshop on New Security
  Paradigms}, 1998, pp. 71--79.

\bibitem{ammann2002scalable}
P.~Ammann, D.~Wijesekera, and S.~Kaushik, ``Scalable, graph-based network
  vulnerability analysis,'' in \emph{Proceedings of the 9th {ACM} Conference on
  Computer and Communications Security}, 2002, pp. 217--224.

\bibitem{ou2006scalable}
X.~Ou, W.~F. Boyer, and M.~A. McQueen, ``A scalable approach to attack graph
  generation,'' in \emph{Proceedings of the 13th {ACM} Conference on Computer
  and Communications Security}, 2006, pp. 336--345.

\bibitem{ingols2006practical}
K.~Ingols, R.~Lippmann, and K.~Piwowarski, ``Practical attack graph generation
  for network defense,'' in \emph{22nd Annual Computer Security Applications
  Conference ({ACSAC})}, 2006, pp. 121--130.

\bibitem{kaynar2016taxonomy}
K.~Kaynar, ``A taxonomy for attack graph generation and usage in network
  security,'' \emph{Journal of Information Security and Applications}, vol.~29,
  pp. 27--56, 2016.

\bibitem{hu2020automated}
Z.~Hu, R.~Beuran, and Y.~Tan, ``Automated penetration testing using deep
  reinforcement learning,'' in \emph{{IEEE} European Symposium on Security and
  Privacy Workshops ({EuroS\&PW})}, 2020, pp. 2--10.

\bibitem{gangupantulu2022terrain}
R.~Gangupantulu, T.~Cody, P.~Park, A.~Rahman, L.~Eisenbeiser, D.~Radke,
  R.~Clark, and C.~Redino, ``Using cyber terrain in reinforcement learning for
  penetration testing,'' in \emph{2022 IEEE International Conference on
  Omni-layer Intelligent Systems (COINS)}, 2022, pp. 1--8.

\bibitem{rishu2023enhancing}
\BIBentryALTinterwordspacing
R.~Rishu, A.~Kakkar, C.~Wang, A.~Rahman, C.~Redino, D.~Nandakumar, T.~Cody,
  R.~Clark, D.~Radke, and E.~Bowen, ``Enhancing exfiltration path analysis
  using reinforcement learning,'' in \emph{Proceedings of the Conference on
  Applied Machine Learning in Information Security ({CAMLIS} 2023)}, ser. CEUR
  Workshop Proceedings, vol. 3652, 2024, pp. 77--90. [Online]. Available:
  \url{https://ceur-ws.org/Vol-3652/paper6.pdf}
\BIBentrySTDinterwordspacing

\bibitem{mathov2019iot}
Y.~Mathov, N.~Agmon, A.~Shabtai, R.~Puzis, N.~O. Tippenhauer, and Y.~Elovici,
  ``Challenges for security assessment of enterprises in the {IoT} era,''
  \emph{arXiv preprint arXiv:1906.10922}, 2019.

\bibitem{ngo2024temporal}
H.~Ngo, M.~Guo, and H.~Nguyen, ``Optimizing cyber response time on temporal
  {Active Directory} networks using decoys,'' in \emph{Proceedings of the
  Genetic and Evolutionary Computation Conference ({GECCO})}, 2024, pp.
  1309--1317.

\bibitem{burleigh2008contact}
\BIBentryALTinterwordspacing
S.~C. Burleigh, ``Dynamic routing for delay-tolerant networking in space flight
  operations,'' in \emph{{SpaceOps} 2008 Conference}, 2008. [Online].
  Available: \url{https://ntrs.nasa.gov/citations/20150014735}
\BIBentrySTDinterwordspacing

\bibitem{moy2023contact}
M.~Moy, R.~Kassouf-Short, N.~Kortas, J.~Cleveland, B.~Tomko, D.~Conricode,
  Y.~Kirkpatrick, R.~Cardona, B.~Heller, and J.~Curry, ``Contact multigraph
  routing: Overview and implementation,'' in \emph{2023 {IEEE} Aerospace
  Conference}, 2023, pp. 1--9.

\bibitem{gangupantulu2021crown}
R.~Gangupantulu, T.~Cody, A.~Rahman, C.~Redino, R.~Clark, and P.~Park, ``Crown
  jewels analysis using reinforcement learning with attack graphs,'' in
  \emph{2021 IEEE Symposium Series on Computational Intelligence (SSCI)}, 2021,
  pp. 1--6.

\bibitem{cody2022exfiltration}
T.~Cody, A.~Rahman, C.~Redino, L.~Huang, R.~Clark, A.~Kakkar, D.~Kushwaha,
  P.~Park, P.~Beling, and E.~Bowen, ``Discovering exfiltration paths using
  reinforcement learning with attack graphs,'' in \emph{2022 IEEE Conference on
  Dependable and Secure Computing (DSC)}, 2022, pp. 1--8.

\bibitem{huang2022surveillance}
L.~Huang, T.~Cody, C.~Redino, A.~Rahman, A.~Kakkar, D.~Kushwaha, C.~Wang,
  R.~Clark, D.~Radke, P.~Beling, and E.~Bowen, ``Exposing surveillance
  detection routes via reinforcement learning, attack graphs, and cyber
  terrain,'' in \emph{2022 21st IEEE International Conference on Machine
  Learning and Applications (ICMLA)}, 2022, pp. 1350--1357.

\bibitem{rahman2024operations}
A.~Rahman, C.~Redino, D.~Nandakumar, T.~Cody, S.~Shetty, and D.~Radke,
  \emph{Reinforcement Learning for Cyber Operations: Applications of Artificial
  Intelligence for Penetration Testing}.\hskip 1em plus 0.5em minus 0.4em\relax
  Wiley-IEEE Press, 2024.

\bibitem{cody2022continuous}
T.~Cody, P.~Beling, and L.~Freeman, ``Towards continuous cyber testing with
  reinforcement learning for whole campaign emulation,'' in \emph{2022 IEEE
  AUTOTESTCON}, 2022, pp. 1--5.

\bibitem{wang2023channels}
C.~Wang, A.~Kakkar, C.~Redino, A.~Rahman, A.~S, R.~Clark, D.~Radke, T.~Cody,
  L.~Huang, and E.~Bowen, ``Discovering command and control channels using
  reinforcement learning,'' in \emph{SoutheastCon 2023}, 2023, pp. 685--692.

\bibitem{wang2024tor}
C.~Wang, C.~Redino, A.~Rahman, R.~Clark, D.~Radke, D.~Nandakumar, T.~Cody, and
  E.~Bowen, ``Discovering command and control ({C2}) channels on {Tor} and
  public networks using reinforcement learning,'' in \emph{SoutheastCon 2024},
  2024, pp. 427--433.

\bibitem{liu2019power}
X.~Liu and C.~Konstantinou, ``Reinforcement learning for cyber-physical
  security assessment of power systems,'' in \emph{2019 IEEE Milan PowerTech},
  2019, pp. 1--6.

\bibitem{bhattacharya2020emulation}
A.~Bhattacharya, T.~Ramachandran, S.~Banik, C.~P. Dowling, and S.~D.
  Bopardikar, ``Automated adversary emulation for cyber-physical systems via
  reinforcement learning,'' in \emph{2020 IEEE International Conference on
  Intelligence and Security Informatics (ISI)}, 2020, pp. 1--6.

\bibitem{banik2023defense}
S.~Banik, T.~Ramachandran, A.~Bhattacharya, and S.~D. Bopardikar, ``Automated
  adversary-in-the-loop cyber-physical defense planning,'' \emph{ACM
  Transactions on Cyber-Physical Systems}, vol.~7, no.~3, pp. 1--25, 2023, art.
  no. 18.

\bibitem{ibrahim2023security}
M.~Ibrahim and R.~Elhafiz, ``Security analysis of cyber-physical systems using
  reinforcement learning,'' \emph{Sensors}, vol.~23, no.~3, 2023, art. no.
  1634.

\bibitem{ibrahim2024industrial}
------, ``Security assessment of industrial control system applying
  reinforcement learning,'' \emph{Processes}, vol.~12, no.~4, 2024, art. no.
  801.

\bibitem{kumar2015timed}
R.~Kumar, E.~Ruijters, and M.~Stoelinga, ``Quantitative attack tree analysis
  via priced timed automata,'' in \emph{Formal Modeling and Analysis of Timed
  Systems ({FORMATS} 2015)}, ser. Lecture Notes in Computer Science, vol.
  9268.\hskip 1em plus 0.5em minus 0.4em\relax Springer, 2015, pp. 156--171.

\bibitem{janisch2023nasimemu}
J.~Janisch, T.~Pevn{\'y}, and V.~Lis{\'y}, ``{NASimEmu}: Network attack
  simulator \& emulator for training agents generalizing to novel scenarios,''
  in \emph{Computer Security. {ESORICS} 2023 International Workshops}, ser.
  Lecture Notes in Computer Science, vol. 14399.\hskip 1em plus 0.5em minus
  0.4em\relax Springer, 2024, pp. 589--608.

\bibitem{koo2026enasim}
K.~J. Koo, D.~Moon, B.~C. Kim, and J.~Y. Lee, ``{E-NASim}: A
  reinforcement-learning-based cyberattack simulation framework with
  pre-/post-state modeling based on {MITRE ATT\&CK},'' \emph{ETRI Journal},
  vol.~48, no.~5, pp. 936--957, 2026.

\bibitem{simon2026nasimjax}
R.~Simon, J.~Carrasquel, E.~Makdis~Antoun, W.~Mees, and P.~Libin, ``{NASimJax}:
  A {GPU}-accelerated policy learning framework for penetration testing,''
  \emph{arXiv preprint arXiv:2603.19864}, 2026.

\bibitem{towers2024gymnasium}
M.~Towers, A.~Kwiatkowski, J.~Terry, J.~U. Balis, G.~De~Cola, T.~Deleu,
  M.~Goul{\~a}o, A.~Kallinteris, M.~Krimmel, A.~KG, R.~Perez-Vicente,
  A.~Pierr{\'e}, S.~Schulhoff, J.~J. Tai, H.~Tan, and O.~G. Younis,
  ``{Gymnasium}: A standard interface for reinforcement learning
  environments,'' in \emph{Advances in Neural Information Processing Systems},
  vol.~38, 2025, pp. 163\,114--163\,129.

\bibitem{cody2022test}
T.~Cody, P.~Beling, and L.~Freeman, ``Test and evaluation harnesses for
  learning systems,'' in \emph{2022 IEEE AUTOTESTCON}, 2022, pp. 1--6.

\bibitem{osband2020behaviour}
\BIBentryALTinterwordspacing
I.~Osband, Y.~Doron, M.~Hessel, J.~Aslanides, E.~Sezener, A.~Saraiva,
  K.~McKinney, T.~Lattimore, C.~Szepesv{\'a}ri, S.~Singh, B.~Van~Roy,
  R.~Sutton, D.~Silver, and H.~van Hasselt, ``Behaviour suite for reinforcement
  learning,'' in \emph{International Conference on Learning Representations
  ({ICLR})}, 2020. [Online]. Available:
  \url{https://openreview.net/forum?id=rygf-kSYwH}
\BIBentrySTDinterwordspacing

\bibitem{casteigts2012time}
A.~Casteigts, P.~Flocchini, W.~Quattrociocchi, and N.~Santoro, ``Time-varying
  graphs and dynamic networks,'' \emph{International Journal of Parallel,
  Emergent and Distributed Systems}, vol.~27, no.~5, pp. 387--408, 2012.

\bibitem{whitbeck2012temporal}
J.~Whitbeck, M.~Dias~de Amorim, V.~Conan, and J.-L. Guillaume, ``Temporal
  reachability graphs,'' in \emph{Proceedings of the 18th Annual International
  Conference on Mobile Computing and Networking ({MobiCom})}, 2012, pp.
  377--388.

\bibitem{fall2003dtn}
K.~Fall, ``A delay-tolerant network architecture for challenged internets,'' in
  \emph{Proceedings of the 2003 Conference on Applications, Technologies,
  Architectures, and Protocols for Computer Communications}, 2003, pp. 27--34.

\bibitem{young2014integrated}
W.~Young and N.~G. Leveson, ``An integrated approach to safety and security
  based on systems theory,'' \emph{Communications of the ACM}, vol.~57, no.~2,
  pp. 31--35, 2014.

\bibitem{collins2024mergespace}
M.~P. Collins, A.~Hussain, J.~P. Walters, C.~Ardi, C.~Tran, and S.~Schwab,
  ``{Merge/Space}: A security testbed for satellite systems,'' in
  \emph{Proceedings of the Workshop on the Security of Space and Satellite
  Systems (SpaceSec)}, 2024.

\bibitem{idan2025aegissat}
R.~Idan, R.~Peled, A.~Ben Siman~Tov, E.~Markus, B.~Zadov, O.~Chodeda,
  Y.~Fadida, O.~Holschke, J.~Plachy, A.~Shabtai, and Y.~Elovici, ``{AegisSat}:
  A satellite cybersecurity testbed,'' in \emph{Proceedings of the Workshop on
  the Security of Space and Satellite Systems (SpaceSec)}, 2025.

\bibitem{remy2025fidelity}
J.~L.~C. Remy, C.~Chang, E.~Ear, and S.~Xu, ``Space cybersecurity testbed:
  Fidelity framework, example implementation, and characterization,'' in
  \emph{Proceedings of the Workshop on the Security of Space and Satellite
  Systems (SpaceSec)}, 2025.

\bibitem{celestrak2026weather}
\BIBentryALTinterwordspacing
T.~S. Kelso, ``{CelesTrak} weather satellite general perturbations data,''
  Orbital element data service, 2026, snapshot retrieved: 2026-08-12, archived
  in artifact. [Online]. Available:
  \url{https://celestrak.org/NORAD/elements/gp.php?GROUP=weather\&FORMAT=tle}
\BIBentrySTDinterwordspacing

\bibitem{skyfield2026}
\BIBentryALTinterwordspacing
B.~Rhodes, ``{Skyfield}: High precision research-grade positions for planets
  and {Earth} satellites, version 1.55,'' Software and documentation, 2026,
  accessed: 2026-08-12. [Online]. Available:
  \url{https://rhodesmill.org/skyfield/earth-satellites.html}
\BIBentrySTDinterwordspacing

\bibitem{vallado2006sgp4}
D.~A. Vallado, P.~Crawford, R.~Hujsak, and T.~S. Kelso, ``Revisiting
  {Spacetrack Report} \#3,'' in \emph{AIAA/AAS Astrodynamics Specialist
  Conference and Exhibit}, 2006.

\bibitem{efron1994bootstrap}
B.~Efron and R.~J. Tibshirani, \emph{An Introduction to the Bootstrap}.\hskip
  1em plus 0.5em minus 0.4em\relax Chapman and Hall/CRC, 1994.

\bibitem{utting2012taxonomy}
M.~Utting, A.~Pretschner, and B.~Legeard, ``A taxonomy of model-based testing
  approaches,'' \emph{Software Testing, Verification and Reliability}, vol.~22,
  no.~5, pp. 297--312, 2012.

\bibitem{shinn2023reflexion}
N.~Shinn, F.~Cassano, A.~Gopinath, K.~Narasimhan, and S.~Yao, ``Reflexion:
  Language agents with verbal reinforcement learning,'' in \emph{Advances in
  Neural Information Processing Systems}, vol.~36, 2023, pp. 8634--8652.

\bibitem{huang2026failure}
\BIBentryALTinterwordspacing
L.~Huang, D.~Nere, T.~Cody, P.~A. Beling, and M.~Jin, ``Failure-aware
  penetration testing via typed failure tokens: From calibrated prediction to
  structured recovery,'' in \emph{Third Conference on Language Modeling
  (COLM)}, 2026. [Online]. Available:
  \url{https://openreview.net/forum?id=uKNhzxTrUv}
\BIBentrySTDinterwordspacing

\bibitem{huang2025capabilities}
L.~Huang, D.~Dave, T.~Cody, P.~A. Beling, and M.~Jin, ``From capabilities to
  performance: Evaluating key functional properties of {LLM} architectures in
  penetration testing,'' in \emph{Proceedings of the 2025 Conference on
  Empirical Methods in Natural Language Processing}.\hskip 1em plus 0.5em minus
  0.4em\relax Association for Computational Linguistics, 2025, pp.
  15\,879--15\,905.

\bibitem{cody2023campaign}
T.~Cody, E.~Meno, P.~Beling, and L.~Freeman, ``Whole campaign emulation with
  reinforcement learning for cyber test,'' \emph{IEEE Instrumentation \&
  Measurement Magazine}, vol.~26, no.~5, pp. 25--30, 2023.

\bibitem{cobbe2020procgen}
\BIBentryALTinterwordspacing
K.~Cobbe, C.~Hesse, J.~Hilton, and J.~Schulman, ``Leveraging procedural
  generation to benchmark reinforcement learning,'' in \emph{Proceedings of the
  37th International Conference on Machine Learning}, ser. Proceedings of
  Machine Learning Research, vol. 119, 2020, pp. 2048--2056. [Online].
  Available: \url{https://proceedings.mlr.press/v119/cobbe20a.html}
\BIBentrySTDinterwordspacing

\bibitem{wolk2022beyond}
\BIBentryALTinterwordspacing
M.~Wolk, A.~Applebaum, C.~Dennler, P.~Dwyer, M.~Moskowitz, H.~Nguyen,
  N.~Nichols, N.~Park, P.~Rachwalski, F.~Rau, and A.~Webster, ``Beyond {CAGE}:
  Investigating generalization of learned autonomous network defense
  policies,'' in \emph{{NeurIPS} Workshop on Reinforcement Learning for Real
  Life}, 2022. [Online]. Available: \url{https://arxiv.org/abs/2211.15557}
\BIBentrySTDinterwordspacing

\bibitem{sengupta2020moving}
S.~Sengupta, A.~Chowdhary, A.~Sabur, A.~Alshamrani, D.~Huang, and
  S.~Kambhampati, ``A survey of moving target defenses for network security,''
  \emph{IEEE Communications Surveys \& Tutorials}, vol.~22, no.~3, pp.
  1909--1941, 2020.

\bibitem{bera2023deterring}
S.~Bera, L.~Glenn, A.~Raghavan, E.~Meno, T.~Cody, and P.~A. Beling, ``Deterring
  adversarial learning in penetration testing by exploiting domain adaptation
  theory,'' in \emph{2023 Systems and Information Engineering Design Symposium
  (SIEDS)}, 2023, pp. 314--318.

\bibitem{xie2021influence}
\BIBentryALTinterwordspacing
A.~Xie, D.~Losey, R.~Tolsma, C.~Finn, and D.~Sadigh, ``Learning latent
  representations to influence multi-agent interaction,'' in \emph{Proceedings
  of the 2020 Conference on Robot Learning}, ser. Proceedings of Machine
  Learning Research, vol. 155, 2021, pp. 575--588. [Online]. Available:
  \url{https://proceedings.mlr.press/v155/xie21a.html}
\BIBentrySTDinterwordspacing

\bibitem{narang2023multiplayer}
\BIBentryALTinterwordspacing
A.~Narang, E.~Faulkner, D.~Drusvyatskiy, M.~Fazel, and L.~J. Ratliff,
  ``Multiplayer performative prediction: Learning in decision-dependent
  games,'' \emph{Journal of Machine Learning Research}, vol.~24, no. 202, pp.
  1--56, 2023. [Online]. Available:
  \url{https://jmlr.org/papers/v24/22-0131.html}
\BIBentrySTDinterwordspacing

\bibitem{brown2022stateful}
\BIBentryALTinterwordspacing
G.~Brown, S.~Hod, and I.~Kalemaj, ``Performative prediction in a stateful
  world,'' in \emph{Proceedings of the 25th International Conference on
  Artificial Intelligence and Statistics}, ser. Proceedings of Machine Learning
  Research, vol. 151, 2022, pp. 6045--6061. [Online]. Available:
  \url{https://proceedings.mlr.press/v151/brown22a.html}
\BIBentrySTDinterwordspacing

\bibitem{cody2026model}
\BIBentryALTinterwordspacing
T.~Cody and P.~A. Beling, ``Model-based testability of dynamical metacognitive
  systems: A radio-frequency case,'' {AAAI} Symposium on Artificial
  Metacognition ({METACOG-26}), Arlington, VA, USA, Nov. 2026. [Online].
  Available:
  \url{https://webcontent.sites.syr.edu/drupal/static/instituteai/pub/2026-10/metacog-26_agenda_26sep26.pdf?VersionId=e2fWAHSQeHroKU3mpIDgnsWVUsq_Rupy}
\BIBentrySTDinterwordspacing

\bibitem{gama2014drift}
J.~Gama, I.~{\v Z}liobait{\.e}, A.~Bifet, M.~Pechenizkiy, and A.~Bouchachia,
  ``A survey on concept drift adaptation,'' \emph{ACM Computing Surveys},
  vol.~46, no.~4, 2014, art. no. 44.

\bibitem{adams2023transfer}
S.~Adams, T.~Cody, R.~S. Roughani, and P.~A. Beling, ``Transfer distance and
  operating envelopes to detect non-stationarity in cyber environments,'' in
  \emph{2023 International Conference on Machine Learning and Applications
  (ICMLA)}, 2023, pp. 900--907.

\bibitem{cody2023towards}
T.~Cody and P.~A. Beling, ``Towards operational resilience for {AI}-based cyber
  in multi-domain operations,'' in \emph{Artificial Intelligence and Machine
  Learning for Multi-Domain Operations Applications V}, ser. Proc. SPIE, vol.
  12538, 2023, art. no. 125381D.

\bibitem{ross2021resilience}
R.~Ross, V.~Pillitteri, R.~Graubart, D.~Bodeau, and R.~McQuaid, ``Developing
  cyber-resilient systems: A systems security engineering approach,'' National
  Institute of Standards and Technology, {NIST} Special Publication 800-160,
  Vol. 2, Rev. 1, 2021.

\end{thebibliography}

\end{document}